# Low-noise erbium-doped NALM fiber laser with dispersion wedges for precision applications

**N.A. Koliada[1,2], A.A. Filonov[1], V.S. Pivtsov[1,3], S.V. Chepurov[1]**

[1] Institute of Laser Physics SB RAS, Novosibirsk, Russia

[2] Institute of Automation and Electrometry SB RAS, Novosibirsk, Russia

[3] Novosibirsk State Technical University, Novosibirsk, Russia

## Abstract

In this work, we propose and experimentally investigate a low-noise figure-9 erbium-doped fiber laser mode-locked via a nonlinear amplifying loop mirror (NALM). We studied the effect of the net cavity dispersion (NCD) on the laser output characteristics. Cavity configurations with NCD values near zero, 0.18 $ps^2$, and 1.9 $ps^2$ were realized. At near-zero NCD, a record intermode beat-note signal-to-noise ratio (SNR) of approximately 90 dB was achieved at a 10 kHz resolution bandwidth (RBW), indicating an extremely low level of intrinsic laser noise. To the best of our knowledge, this is the first study of an erbium-doped NALM fiber laser operating at a pulse repetition rate exceeding 50 MHz with a normal NCD greater than 0.18 $ps^2$, as well as the first demonstration of such a laser with a record-high normal NCD of 1.9 $ps^2$. In all cases, stable self-starting mode-locking was observed upon increasing the pump laser diode power. Furthermore, intracavity dispersion wedges (DW) were applied for the first time to control the NCD in such lasers, compressing the pulse duration from 200 fs to 110 fs and broadening the optical spectrum from 25 nm to 40 nm while maintaining the pulse repetition rate and average output power. Thus, the laser parameters can be flexibly tailored to specific applications without compromising self-starting mode-locking or output quality. Owing to these capabilities, the developed laser can advance precision optical metrology, microwave photonics, high-resolution spectroscopy, optical remote sensing, and precision navigation and communication systems.

## Keywords

NALM fiber laser, mode-locking, net cavity dispersion, dispersion wedges, intermode beat-note SNR, pulse duration

## Introduction

Fiber technologies have long extended beyond optical communications [1], where they were first widely applied and continue to develop actively. Today, they are used in virtually all areas of science and technology - from distributed and biomedical sensors [2] to high-power industrial laser systems [3] and precision material processing [4]. Fiber lasers and amplifiers efficiently convert pump power, dissipate heat well, provide high-quality beams, and are compact and robust against external disturbances. Among them, mode-locked femtosecond fiber lasers occupy a special place, combining ultrashort pulse generation with high reliability [5]. Configurations based on polarization-maintaining (PM) fibers [6] are particularly promising and are already applied in micromachining [7], bioimaging [8,9], and optical metrology [10].

One of the most important applications of femtosecond fiber lasers is the development of optical frequency combs (OFCs) based on them [11-14]. The spectrum of such a laser consists of a multitude of narrow, equidistant spectral lines. If their positions are stabilized along the frequency axis, the laser acts as a kind of "ruler" in the frequency domain. This ruler links optical frequencies to one another as well as to the radio-frequency (RF) domain, in which time and frequency standards operate. Frequency combs based on erbium-doped fiber lasers are characterized by low noise and relatively low cost. Consequently, they have become the primary femtosecond light sources for time and frequency metrology. They are used to compare optical atomic clocks with uncertainties at the $10^{-18}$ level [15], to generate ultrastable RF signals [16], and for space-based measurements and navigation [17].

One of the key tasks of an OFC is transferring the frequency stability of an optical standard [18-20]. The comb must 'copy' this stability to other optical frequencies or to the RF domain without introducing significant excess noise or distortion. The performance of the comb is primarily determined by the characteristics of the master femtosecond laser. Feedback loops suppress noise only within a limited frequency band. Frequency, phase, and amplitude fluctuations beyond this bandwidth are transferred into the noise of the comb lines. In fiber lasers, these noises are associated with amplified spontaneous emission in the active fiber, pump noise, and technical noise. Nonlinear and dispersive effects convert pulse amplitude fluctuations into frequency fluctuations. Therefore, the primary requirement for a comb oscillator is a low intrinsic noise level. One effective way to reduce it is operating near zero NCD [21].

A second important requirement is short pulse duration [22, 23]. The intrinsic spectrum of the laser is typically too narrow for metrological applications. Therefore, the output radiation is amplified and its spectrum is broadened in highly nonlinear fibers to cover the wavelengths of various optical standards. Using a shorter initial pulse with higher peak power reduces the required length of the nonlinear fiber. As a result, the broadening process remains more coherent, with lower noise amplification. Recent studies show that with an appropriate choice of the broadening regime, the supercontinuum noise can approach the noise level of the seed laser. Pulse duration is also significant for the master oscillator itself: longer pulses are accompanied by increased intrinsic noise and timing jitter [24].

The achievable noise performance and pulse durations largely depend on the mode-locking mechanism. The widely used mechanism based on nonlinear polarization evolution (NPE) produces short pulses, but such lasers are sensitive to temperature fluctuations and mechanical perturbations. Consequently, lasers based on a NALM are attracting increasing attention. In NALM fiber lasers, passive mode-locking relies on the interferometric conversion of a nonlinear phase shift into power-dependent transmission [25,26]. A NALM is a fiber Sagnac interferometer comprising a coupler and a loop containing both active and passive fibers. Due to the asymmetric placement of the active fiber, counter-propagating waves are amplified at different stages of their round-trip through the loop and accumulate different Kerr phase shifts. Their interference at the coupler acts as a fast saturable absorber that requires no polarization-controlling elements. As a result, the cavity can be constructed entirely from PM fibers. The resulting phase difference determines the energy redistribution between the coupler ports. For high-intensity ultrashort pulses, the differential phase shift between counter-propagating waves reaches $\pi$, switching the interferometer to a transmissive state. The low-intensity background (continuous-wave radiation) is reflected back and suppressed. Incorporating a nonreciprocal phase bias element ensures reliable self-starting. Such cavities are significantly more stable than NPE-based lasers and are less sensitive to external perturbations.

Two cavity architectures are traditionally implemented using a NALM: figure-8 lasers [27, 28] and figure-9 lasers [29–31]. In figure-8 lasers, the cavity consists of two loops connected by a common central coupler. One loop forms the main ring cavity, while the other serves as the NALM. In figure-9 lasers, a linear cavity is terminated on one end by a conventional reflector and on the other by the NALM with a nonreciprocal phase shift introduced in its loop.

The figure-9 fiber laser architecture outperforms the conventional figure-8 configuration by replacing the second loop with a linear arm, which resolves the self-starting issue by enabling the introduction of an initial phase bias. Furthermore, the linear section makes it possible to minimize the total cavity length for higher pulse repetition rates and significantly simplifies the control of NCD and repetition rate by incorporating various bulk optical elements into the linear arm.

By varying the gain (pump power) and cavity dispersion, different mode-locking regimes can be achieved in a NALM laser - namely, the soliton, stretched-pulse, and dissipative soliton regimes. This flexibility allows the laser to be simultaneously optimized for both pulse duration and noise performance. Taken together, these advantages make the NALM fiber laser a promising candidate as a master oscillator in optical frequency combs for transferring the frequency stability of optical standards [32–37].

In this work, we developed and investigated a figure-9 erbium-doped NALM fiber laser for metrological applications. The laser characteristics were measured at different NCD values obtained using specialty optical fibers, and, for the first time, a configuration incorporating intracavity dispersion wedges for continuous NCD tuning was implemented. Record-high values of the intermode beat-note signal-to-noise ratio were achieved.

## 2. Experimental setup / Methods

The cavity configuration of the implemented NALM laser is shown in Fig. 1. It comprises a fiber ring section and a linear section composed of bulk optical elements. The linear and ring sections are coupled via a fiber-pigtailed polarization beam splitter (fiber PBS). In the ring section, the laser radiation propagates simultaneously clockwise and counterclockwise. The phase difference between these two waves affects the transmission and reflection of the nonlinear mirror. This phase difference is achieved through the asymmetric placement of the active erbium-doped fiber relative to the loop mirror output, combined with a Faraday rotator and half-wave ($\lambda/2$) and quarter-wave ($\lambda/4$) waveplates in the linear part of the cavity. Because all fiber components of the laser are polarization-maintaining, the laser exhibits lower sensitivity to external perturbations compared to lasers mode-locked via nonlinear polarization rotation.

An erbium-doped fiber (nLight Liekki Er110-4/125-PM) with a chromatic dispersion parameter of -25 ps/(nm·km) was used as the gain medium. Pumping was provided by a diode laser emitting at 976 nm with a maximum output power of 1 W.

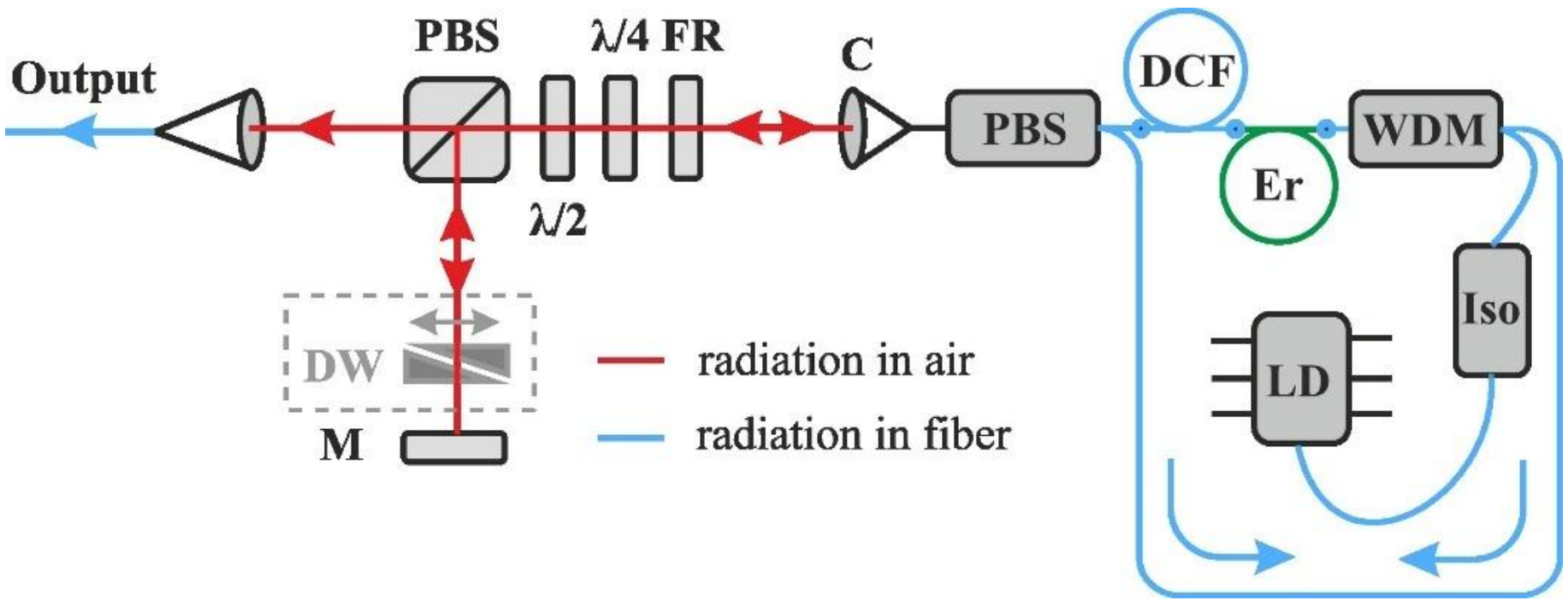

Fig. 1. Schematic diagram of the Er-doped NALM fiber laser with dispersion wedges. M: mirror, DW: dispersion wedges (optional), PBS: polarization beam splitter, $\lambda/2$ and $\lambda/4$: waveplates, FR: Faraday rotator, C: collimator, DCF: dispersion-compensating fiber, Er: erbium-doped fiber, WDM: wavelength-division multiplexer, Iso: optical isolator, LD: laser diode.

For coarse tuning of the NCD, a dispersion-compensating fiber (DCF) with a dispersion parameter of -70 ps/(nm·km) (Force Photonics HNLF DS) was added to the ring section of the cavity. Several cavity elements have fiber pigtails (PM1550 fiber) with a dispersion parameter of 18 ps/(nm·km). In the second stage of the work, antireflection-coated silicon dispersion wedges were added to the linear section for fine NCD tuning. These wedges exhibit a group velocity dispersion of 11550 $fs^2$/cm (-894 ps/(nm·km) @ 1560 nm), which is an order of magnitude larger than that of the DCF. One of these wedges is mounted on a precision translation stage for transverse displacement across the laser beam. Translating this element enables continuous variation of the NCD.

The laser output is formed by a bulk PBS in the linear section of the cavity. For convenient use, this output beam is coupled into a PM1550 optical fiber using a collimator. Subsequently, the output radiation is directed to measurement instruments to record the optical spectrum (Yokogawa AQ6374), radio frequency (RF) spectrum (Rohde&Schwarz FSV 10 Hz - 4 GHz), autocorrelation traces (Femtochrome FR-103 XL), and output power (Thorlabs PM100A).

## 3. Results

### 3.1. First Stage

In the first stage of this work, various cavity configurations with NCD values near zero, 0.18 $ps^2$, and 1.9 $ps^2$ at a wavelength of 1550 nm were investigated. The laser pulse repetition rates were 100 MHz, 55 MHz, and 8.5 MHz, respectively. Normal NCD was achieved using PM DCF and erbium-doped fiber (dispersion wedges were not used at this stage). In this study, an erbium-doped NALM laser operating at a pulse repetition rate exceeding 50 MHz with a normal NCD greater than 0.15 $ps^2$ was investigated for the first time. Furthermore, an erbium-doped NALM laser with a record-high normal NCD of 1.9 $ps^2$ was also studied for the first time.

The average output power, pulse duration, optical spectrum, RF spectrum (summarized in Table 1), and self-starting mode-locking conditions (combinations of rotation angles for the $\lambda/2$ and $\lambda/4$ waveplates) were measured for the three cavity configurations. Figure 2 shows the RF spectrum of intermode beat notes at near-zero NCD. The SNR of the fundamental beat note was approximately 90 dB (RBW: 10 kHz).

Table 1. Characteristics of the developed NALM laser for different NCD values at a pump diode power of 400 mW.

| NCD ($ps^2$) | Repetition rate (MHz) | Average power (mW) | Optical spectral FWHM (nm) | Pulse duration | SNR (dB), RBW 10 kHz |
| --- | --- | --- | --- | --- | --- |
| 1.9 | 8.5 | 6 | 0.5 | 300 ps | 70 |
| 0.18 | 55 | 7 | 5 | 12 ps | 80 |
| ≈0 | 100 | 15 | 25 | 200 fs | 90 |

NALM: nonlinear amplifying loop mirror, NCD: net cavity dispersion, FWHM: full width at half maximum, SNR: signal-to-noise ratio, RBW: resolution bandwidth.

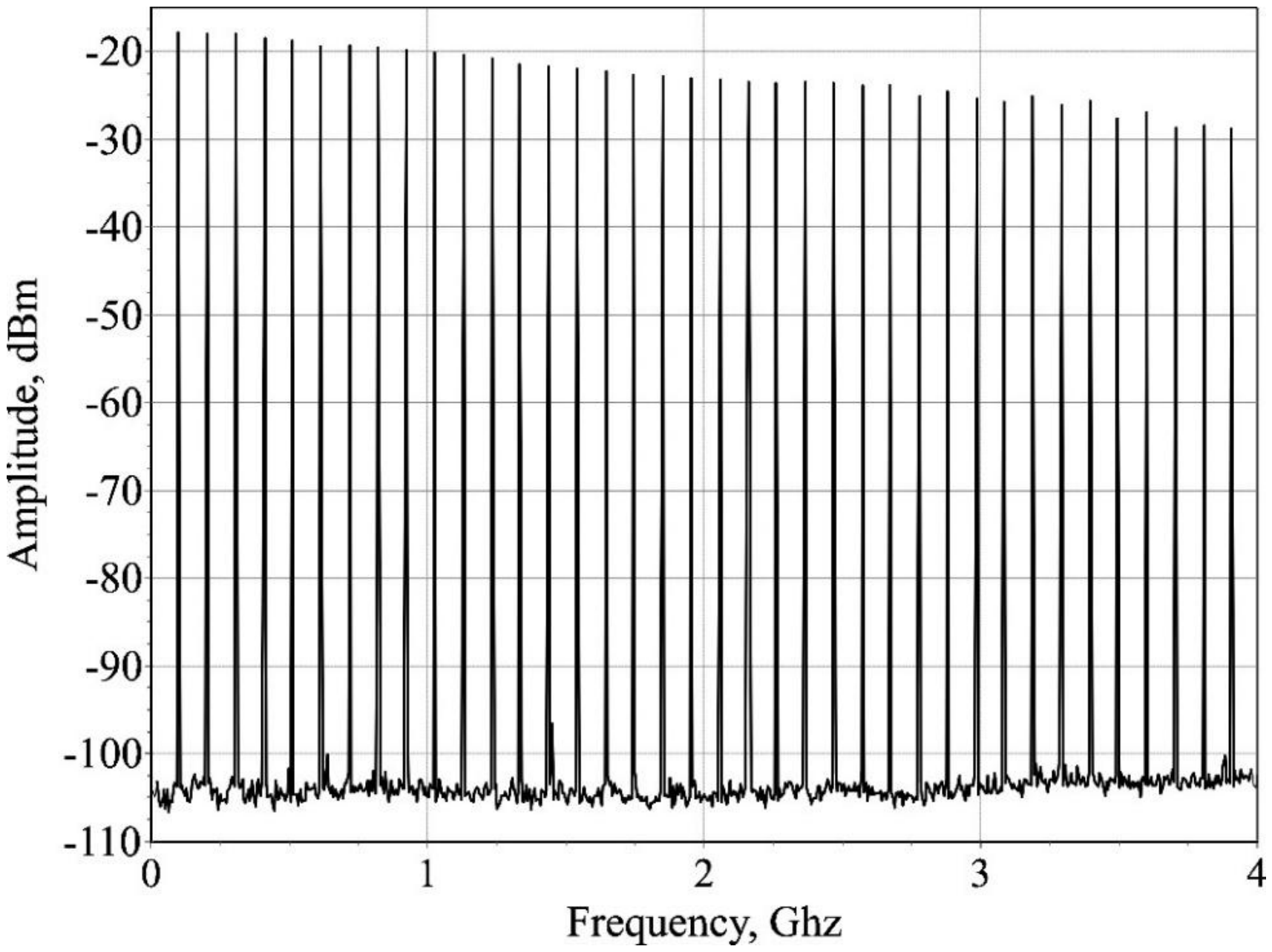

Fig. 2. Intermode beat-note RF spectrum of the developed fiber laser at a 100 MHz pulse repetition rate (RBW: 10 kHz)

During the investigation of the implemented laser with near-zero NCD, various mode-locking regimes were observed. Upon self-starting mode-locking (at high pump power), a multi-pulse regime per cavity round-trip was registered. In this state, the optical spectrum envelope exhibited one to three peaks, while the central wavelength was 1560 nm. The full width at half maximum (FWHM) of the optical spectrum varied from 12 to 53 nm depending on the pump laser diode power and the rotation angles of the waveplates. As the pump power was reduced, the fiber laser transitioned to a single-pulse regime with a pulse duration of 200 fs (Fig. 3(a)). Figure 3(b) presents the optical spectrum of the laser in the single-pulse regime, with a spectral width of 25 nm.

At an NCD of 1.9 $ps^2$, wavelength tuning from 1557.7 to 1559.7 nm was observed in the pulsed regime depending on the waveplate orientations, without losing mode-locking (Fig. 4). Depending on the pump power and waveplate orientations, the pulse duration varied from 300 to 120 ps.

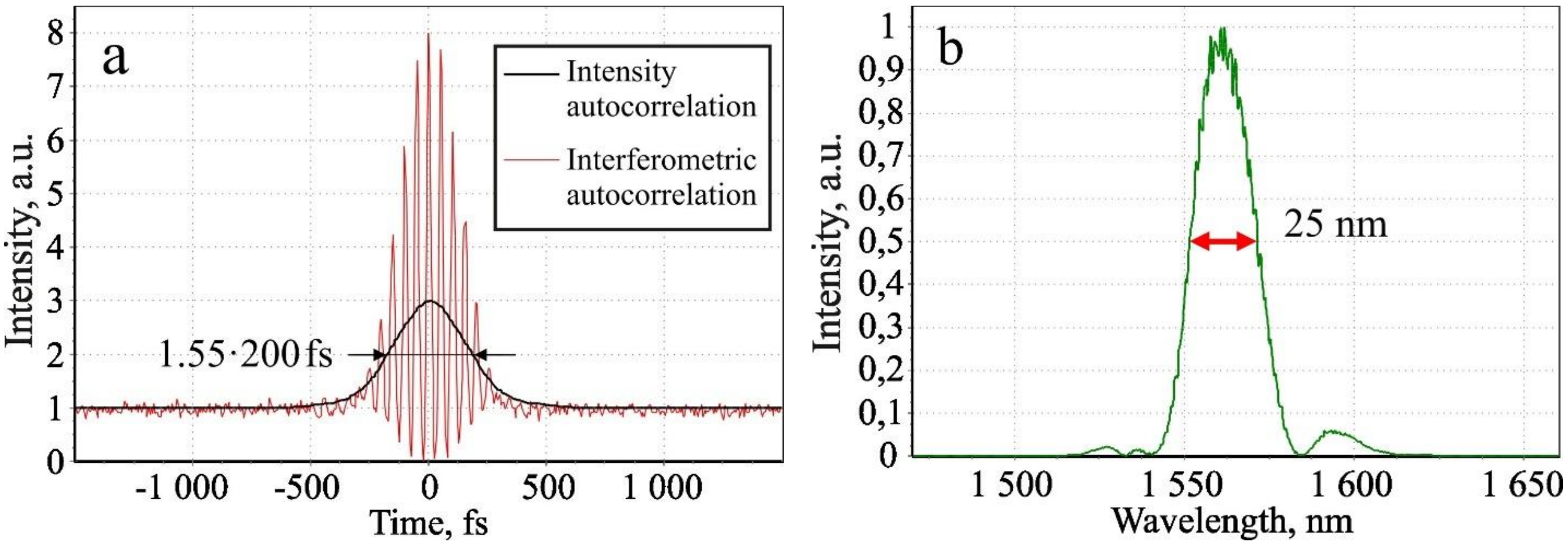

Fig. 3. Output characteristics of the developed NALM laser in the single-pulse regime at near-zero NCD: (a) autocorrelation traces (resolution: 1 fs) and (b) Optical spectrum (resolution: 0.5 nm).

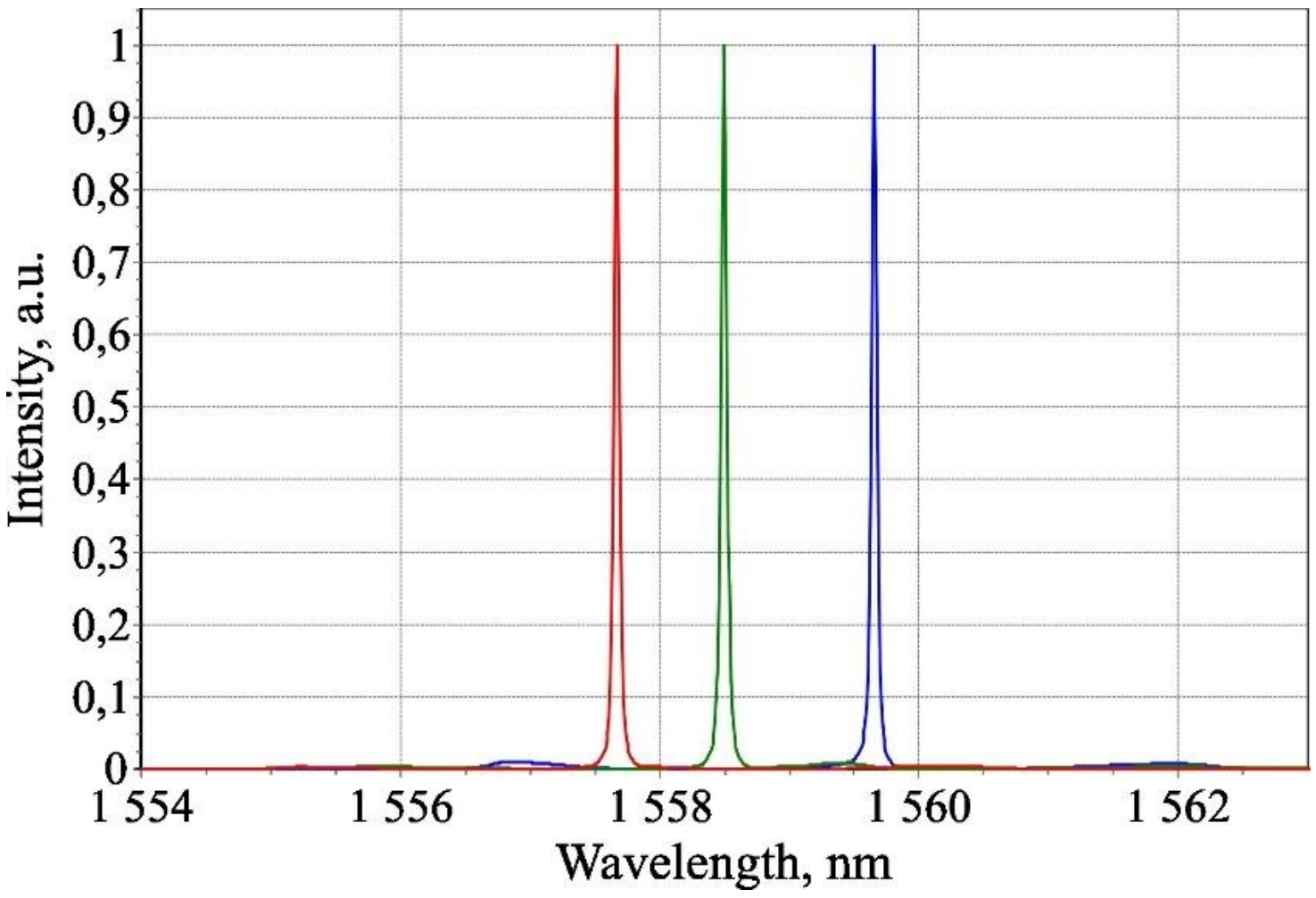

Fig. 4. Optical spectra at different waveplate positions in the pulsed regime of the NALM laser at an estimated NCD of ~1.9 $ps^2$ (resolution: 0.05 nm).

## 3.2. Self-starting mode-locking maps

Figure 5 presents the self-starting mode-locking maps for the investigated laser. Self-starting occurred when the pump power was increased to 900 mW. Subsequently, the pump power was reduced to zero, and the waveplates were rotated in 2.5° steps. The pump power was then raised back to 900 mW, and the occurrence of self-starting mode-locking was recorded. This procedure was repeated until a total rotation of 180° was reached for each waveplate.

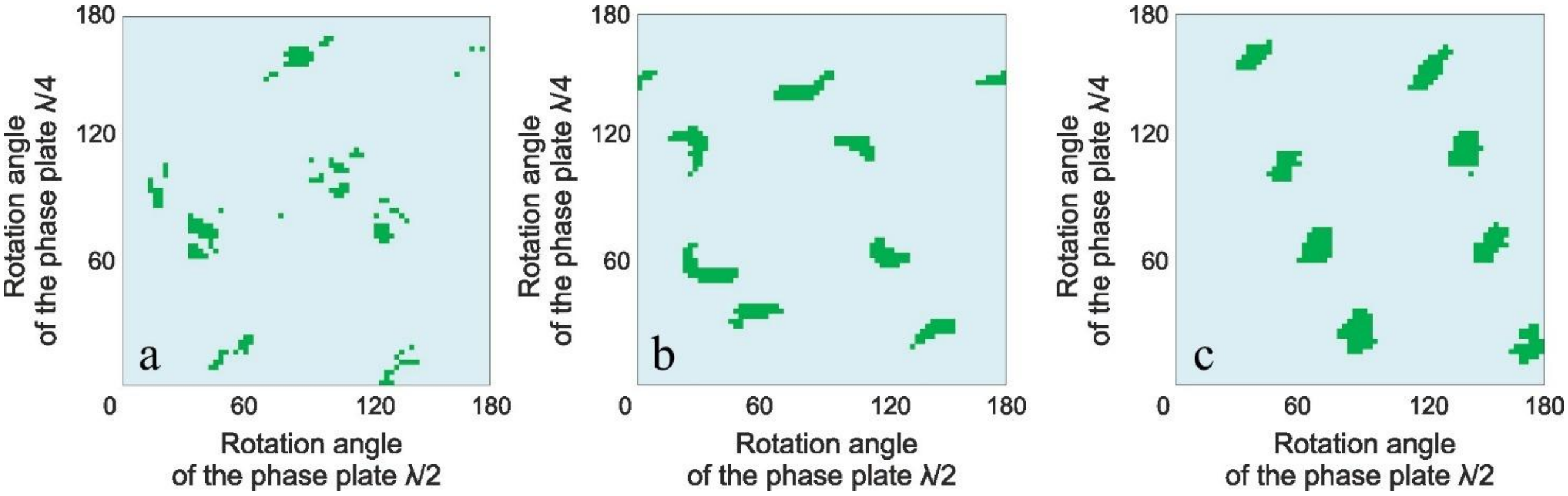

Fig. 5. Self-starting mode-locking maps for the NALM fiber laser at NCD values of (a) 1.9 $ps^2$, (b) 0.18 $ps^2$, and (c) near zero.

## 3.3. Second stage: Dispersion wedges

To further improve the performance of the NALM fiber laser, antireflection-coated silicon dispersion wedges were added to the free-space section of its cavity (see Fig. 1). Typically, the NCD is tuned by varying the intracavity fiber length. However, achieving high precision with this approach is extremely difficult due to the specifics of the fiber splicing process. The use of dispersion wedges overcomes this limitation: first, coarse tuning of the intracavity dispersion is performed using optical fibers, followed by fine-tuning with the dispersion wedges.

Incorporating dispersion wedges significantly improved the optical characteristics of the laser output. The pulse duration decreased from 200 fs to 110 fs (Fig. 6, Table 2), while the optical spectral FWHM increased from 25 nm to 40 nm. The pulse repetition rate in these experiments was 100 MHz.

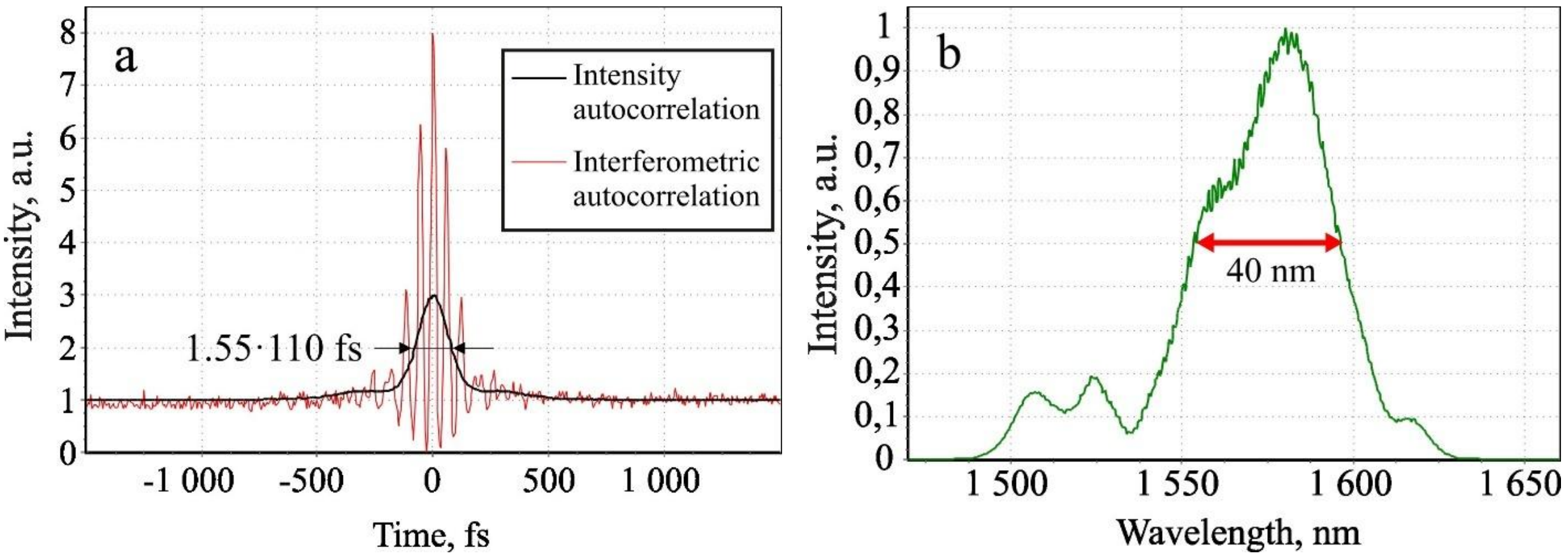

Fig. 6. Output characteristics of the developed NALM laser with dispersion wedges: (a) autocorrelation traces (resolution: 1 fs) and (b) optical spectrum (resolution: 1 nm).

Table 2. Output characteristics of the developed NALM fiber laser with and without dispersion wedges at a pump diode power of 400 mW.

| Configuration | Average power (mW) | Optical spectral FWHM (nm) | Pulse duration (fs) |
| --- | --- | --- | --- |
| Without DW | 15 | 25 | 200 |
| With DW | 14 | 40 | 110 |

NALM: nonlinear amplifying loop mirror, DW: Dispersion wedges, FWHM: full width at half maximum.

## Discussion

In the first stage of this work, various cavity configurations of the NALM fiber laser with NCD values near zero, 0.18 $ps^2$, and 1.9 $ps^2$ at a wavelength of 1550 nm were investigated (without using dispersion wedges). The laser pulse repetition rates were 100 MHz, 55 MHz, and 8.5 MHz, respectively. The self-starting mode-locking conditions proved to be similar for all examined cavity configurations. Once the waveplates are adjusted, mode-locking is achieved by increasing the pump laser diode power. Consequently, the laser output characteristics can be modified simply by varying the length of the normal-dispersion fiber inside the cavity. This advantage expands the applicability of this type of laser across various fields of science and technology. In the large positive net dispersion regime, the pulse is significantly stretched in time, the peak power and nonlinear phase shift remain moderate, and the pulse does not break up into multiple pulses as its energy increases [38,39]. After amplification, such a chirped pulse can be compressed to femtosecond or sub-picosecond durations using a dispersive element, such as a diffraction grating or a fiber Bragg grating. As a result, high-energy pulses can be obtained for applications in areas such as nonlinear optics and materials processing.

At near-zero NCD, the resulting pulse repetition rate was 100 MHz and the pulse duration was 200 fs. The laser design allows the pulse repetition rate to be increased by reducing the cavity length. In this work, however, our goal was to realize a laser operating specifically at a 100 MHz repetition rate for subsequent metrological applications - namely, to develop a femtosecond fiber OFC based on it. The SNR of the fundamental intermode beat notes was approximately 90 dB (Fig. 2) at a RBW of 10 kHz, which is a record-high value for fiber lasers and indicates a low level of intrinsic laser noise. The maximum value reported in previous studies for this type of laser (without active frequency stabilization or noise suppression systems) is approximately 80 dB [23, 40]. At a frequency of 4 GHz (limited by the upper frequency range of the RF spectrum analyza Thus, the laser parameters can be flexibly tailored to specific applications without compromising self-starting mode-locking or output quality. er), the SNR of the 40th harmonic of the intermode beat note maintains an SNR of about 70 dB, further demonstrating the low intrinsic noise of the developed laser.

At an NCD of 1.9 $ps^2$, wavelength tuning from 1557.7 to 1559.7 nm was observed in the pulsed regime depending on the waveplate orientations, without losing mode-locking (Fig. 4). The tuning occurred in discrete steps. This stepwise tuning of the central wavelength likely arises because changes in the phase relationships (linear phase shift, modulation depth, and nonlinear phase difference) shift the NALM spectral transmission curve. At other NCD values, such tuning was not observed because the tuning range is significantly smaller than the width of the optical spectra.

Figure 5 shows the self-starting mode-locking maps of the developed laser at different NCD values. As can be seen, varying the NCD transforms the maps; however, even at a large positive NCD, a substantial number of self-starting mode-locking regions remain. Thus, the laser output characteristics can be modified simply by varying the length of the normal-dispersion fiber inside the cavity. This advantage expands the applicability of this type of laser across various fields of science and technology.

In the second stage of the work, two dispersion wedges were added to the free-space section of the cavity. The use of these wedges significantly improved the optical characteristics of the laser output: the pulse duration decreased from 200 fs to 110 fs (Table 2). The wedges enable high-precision tuning of the NCD via their smooth translation. Precise NCD adjustment is essential for achieving the minimal pulse durations. As shown in Table 2, adding the dispersion wedges had virtually no effect on the output power while enabling a significant reduction in pulse duration, which is important for further applications of the laser in various fields of science and technology.

## Conclusion

A unique low-noise femtosecond erbium-doped NALM fiber laser in a figure-9 configuration with dispersion wedges was implemented and investigated. The laser exhibits stable self-starting mode-locking across different values of NCD. The dispersion wedges allow for smooth tuning of the pulse duration and the optical spectral width of the laser output. The final laser parameters include a pulse repetition rate of 100 MHz, a pulse duration of 110 fs, and an average output power of 14 mW at a pump power of 400 mW. A record-high signal-to-noise ratio of approximately 90 dB (at an RBW of 10 kHz) was achieved for the fundamental intermode beat notes of this type of laser in free-running operation (without active frequency stabilization or noise suppression systems). Furthermore, to the best of our knowledge, this is the first study of an erbium-doped NALM fiber laser operating at a pulse repetition rate exceeding 50 MHz with an NCD greater than 0.18 $ps^2$, as well as the first investigation of such a laser with a record-high normal NCD of 1.9 $ps^2$.

Thus, depending on the intended application, the output characteristics of the developed laser (pulse duration, spectral width, and repetition rate) can be flexibly varied while maintaining self-starting mode-locking. Owing to its unique capabilities, this laser source can advance various fields of science and technology, such as precision optical metrology, microwave photonics, high-resolution spectroscopy, optical remote sensing, and precision navigation and communication systems.

This study was carried out within the framework of the state assignment (Project No. 075-00468-26-00) using the equipment of the "Femtosecond Laser Complex" Center for Shared Use at the Institute of Laser Physics, Siberian Branch of the Russian Academy of Sciences.